\documentclass[letterpaper,journal]{IEEEtran}
\usepackage{amsmath,amsfonts}
\usepackage{array}
\usepackage[caption=false,font=normalsize,labelfont=sf,textfont=sf]{subfig}
\usepackage{textcomp}
\usepackage{stfloats}
\usepackage{xurl}
\usepackage{graphicx}
\usepackage{xcolor}
\usepackage{cite}
\usepackage{multirow}
\usepackage{makecell}
\usepackage{enumitem}
\usepackage[
    colorlinks=true,
    linkcolor=black,
    citecolor=black,
    urlcolor=blue,
    bookmarks=true,
    bookmarksnumbered=true,
    unicode=true
]{hyperref}

\newcommand{\SC}{SC\textsuperscript{3}}
\setlist[itemize]{leftmargin=1.5em,itemsep=0.35em,topsep=0.35em}
\begin{document}

\title{In-Orbit Computing-Empowered Internet of Embodied AI Agents}

\author{\IEEEauthorblockN{Yanmin Wang, Shijie Wei, Wei Feng, \emph{Senior Member, IEEE}, Qingqing Wu, \emph{Senior Member, IEEE}, \\and Ying-Chang Liang, \emph{Fellow, IEEE}}
\thanks{Y. Wang is with the School of Information Engineering, Minzu University of China, Beijing 100081, China (email: wangyanmin@muc.edu.cn).

S. Wei and W. Feng (corresponding author) are with the Department of Electronic Engineering, and also with the State Key Laboratory of Space Network and Communications, Tsinghua University, Beijing 100084, China (email: weisj25@mails.tsinghua.edu.cn, fengwei@tsinghua.edu.cn).

Q. Wu is with the Department of Electronic Engineering, Shanghai Jiao Tong University, Shanghai 200240, China (email: qingqingwu@sjtu.edu.cn).

Y.-C. Liang is with the Institute of Fundamental and Frontier Sciences, and also with the Center for Intelligent Networking and Communications, University of Electronic Science and Technology of China, Chengdu 611731, China (email: liangyc@ieee.org).}
}

\markboth{IEEE Wireless Communications}%
{Wang \MakeLowercase{\textit{et al.}}: In-Orbit Computing-Empowered Internet of Embodied AI Agents}

\maketitle

\begin{abstract}
Embodied artificial intelligence (AI) agents can extend unmanned operations to remote, disaster-affected, marine, and low-altitude areas, where terrestrial communication and computing infrastructure is often limited or unavailable, while in-orbit capabilities provide a promising alternative. With in-orbit computing, space processing and satellite communications can be integrated to support the Internet of embodied AI agents (IoA), enabling coordinated unmanned operations. This article presents a novel architecture for the IoA based on a reflex-arc-inspired sensing--communication--computing--control (\SC) closed loop. The closed-loop negentropy rate (CNER) is adopted as a task-oriented objective for coordinating communication and computing resources. Accordingly, we investigate vertical edge--in-orbit--cloud and horizontal multi-satellite collaborative computing, and discuss a water-sampling model for collaborative sensing and operational-capability entropy (OCE)-aware command delivery. A case study on sensing-data partitioning shows that the optimal data partition depends jointly on the communication rate and in-orbit computing capacity, underscoring  the necessity of task-oriented communication--computing co-design. Finally, we outline open research issues and highlight the importance of systems-level thinking in advancing in-orbit computing-empowered IoA.
\end{abstract}


\section{Introduction}
\IEEEPARstart{I}{n} the next stage of artificial intelligence (AI), the embodied AI agents, e.g., ground robots, autonomous aerial vehicles (AAVs), and autonomous vessels, are increasingly expected to perceive physical environments, reason about shared tasks, and act under real-world uncertainty~\cite{yi2026wcm}.
An individual embodied AI agent generally has limited field of view, processing capability, battery capacity, and fault tolerance, making it difficult to sustain complex tasks without assistance from other agents or support from external communication and computing infrastructure. These limitations motivate the \emph{Internet of embodied AI agents} (IoA). Such IoA aims not merely to exchange messages among individual agents, but to enable them to share situational awareness and complete complex tasks that exceed the sensing, computing, or execution capability of any individual one~\cite{fang2026engineering,lei2025network}.

\begin{figure*}[t]
	\centering
	\includegraphics[width=0.76\textwidth]{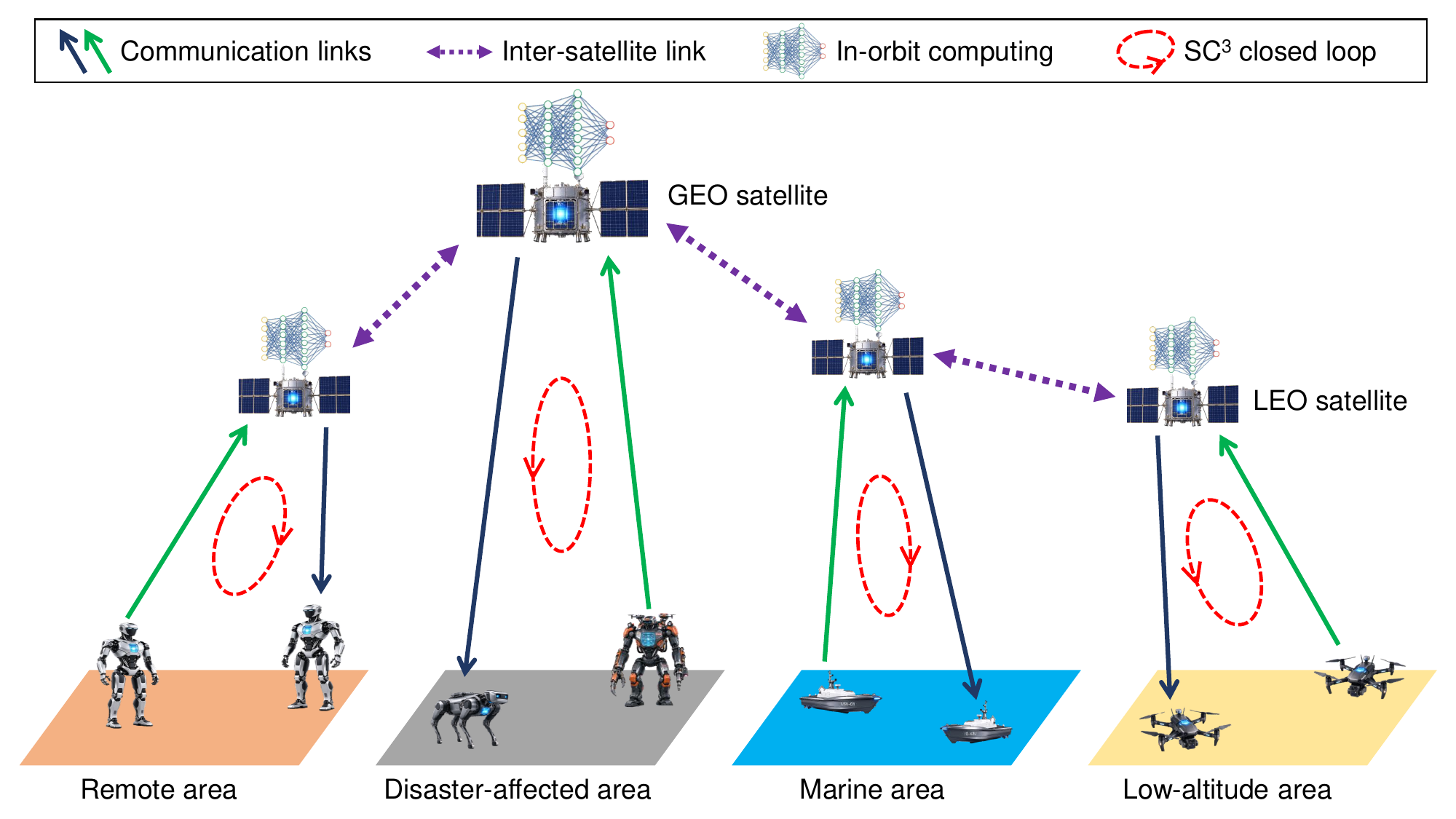}
	\caption{Illustration of the in-orbit computing-empowered IoA. GEO and LEO satellites provide integrated communication and computing services to coordinate sensing and operational agents in remote, disaster-affected, marine, and low-altitude areas for complex task execution.}
	\label{fig:architecture}
\end{figure*}

This vision is especially valuable in the four scenarios illustrated in Fig.~\ref{fig:architecture}. In remote areas, embodied agents can support mining, infrastructure maintenance, and scientific exploration. In disaster-affected areas, they can conduct search and rescue, firefighting, and hazardous-material handling to avoid continuously exposing people to danger. In marine areas, autonomous surface and underwater platforms can inspect offshore facilities, monitor environmental conditions, and assist emergency response. In low-altitude areas, AAV swarms can perform logistics, mapping, firefighting, and surveillance. In these scenarios, the primary motivation is not simply labor substitution, but achieving the ability to reach dangerous or inaccessible locations, sustain operations, and combine complementary capabilities across multiple heterogeneous agents.

Establishing the IoA is essential for enabling heterogeneous embodied agents to operate synergistically. However, 
terrestrial communication and computing infrastructure cannot consistently provide the required support of IoA because of its inherent limitations.
In remote deserts, mountains, and polar regions, base stations, fiber backhaul, and edge data centers may be sparse or entirely absent, leaving agents without reliable connectivity or accessible external computation resources~\cite{saarnisaari2020remote}. Terrestrial coverage in marine areas is often intermittent, while low-altitude operations can move rapidly between coverage areas and encounter obstructed terrestrial links. Besides, disasters can damage power supplies, communication sites, and computing facilities precisely when IoA is most urgently needed. 

In the four scenarios discussed above, geostationary earth orbit (GEO) and low earth orbit (LEO) satellites can provide wide-area and potentially ubiquitous communication services. However, communication connectivity alone does not guarantee effective IoA. On one hand, owing to stringent size, weight, and power constraints, some individual agents cannot accommodate high-gain satellite communication terminals, which constrains their access rate to satellites. On the other hand, when satellites are used merely as communication relays, all data required for heterogeneous-agent collaboration need to be backhauled to remote cloud servers for computation. The resulting propagation, routing, gateway-queueing, cloud-processing, and command-return delays can accumulate into excessive end-to-end latency. It could therefore fail to support timely closed-loop coordination in the IoA.

In-orbit computing can mitigate these limitations by colocating processing capabilities with satellite communication payload. Recent experiments and deployment announcements indicate progress from stand-alone onboard processing toward networked constellation-scale computing. Hewlett Packard Enterprise (HPE) Spaceborne Computer-2 has demonstrated commercial server-level computing capability on the International Space Station, including cloud-connected genomics processing~\cite{microsoft_hpe}. Xinhua reported that China's Three-Body Computing Constellation had conducted networked AI computing experiments in space~\cite{xinhua_threebody}. Kepler Communications has announced a space-based cloud infrastructure using computing modules distributed across optically interconnected satellites~\cite{kepler_cloud}, while Starcloud reported that its Starcloud-1 demonstration operated a data-center-level graphics processing unit (GPU) and trained a small educational language model in orbit~\cite{starcloud1}.

When in-orbit computing is available, agents can jointly use satellite communication and computing resources rather than relying on satellites solely as relays. Realizing this potential, however, requires managing the complexity of task-oriented IoA systems, which may span heterogeneous agents and models, time-varying links, and edge, orbital, and cloud resources. Optimizing individual components does not necessarily improve the ultimate performance of tasks. From a systems perspective, a feasible and efficient approach is to establish a fundamental structure with which these components can be analyzed jointly. Specially, the sensing--communication--computing--control (\SC) loop can be adopted as this structure~\cite{fang2026engineering,lei2025network}. Within such a loop, observations from sensing agents are uploaded and processed by one or more compute satellites, and the resulting decisions are returned to operational agents before the execution deadlines. With satellites acting as \emph{in-orbit commanders}, as shown in Fig.~\ref{fig:architecture}, this organization can reduce end-to-end latency and improve resource efficiency. It also shifts the focus of design from isolated links and processors to the \SC\ loop~\cite{fang2025jsac}.

In this article, we propose an in-orbit computing-empowered IoA architecture centered on closed-loop operation. Specifically, we introduce the \SC\ loop as the fundamental operational structure of the IoA and define the closed-loop negentropy rate (CNER) as a unified, task-oriented objective to guide system-level design. Under this framework, we investigate vertical collaborative computing across edge, in-orbit, and cloud resources, as well as horizontal collaborative computing among multiple satellites. To support more complex tasks, we further discuss collaborative sensing and operational-capability-aware command delivery. We then present a case study on sensing-data partitioning to quantitatively demonstrate the coupling between communication and computing resource allocation. Finally, we identify several open research issues to stimulate further investigation on in-orbit computing-empowered IoA.

\section{Closed-Loop Model and Negentropy Rate}
\subsection{\SC\ Loop: Fundamental Structure of IoA}
A complex task performed jointly by multiple embodied AI agents can be decomposed into independent or coupled \SC\ loops. A sensing agent first observes the controlled object and its environment. The sensing data are delivered through a satellite access link and, when required, inter-satellite links to one or more compute satellites, which extract task-relevant information and generate a decision. The corresponding control command is then returned through inter-satellite and satellite access links to an operational agent, which executes the instructed action and changes the physical state of the controlled object. The next observation closes the cycle. This structure resembles a biological reflex arc: the sensing agent acts as a receptor, the sensing-data upload path as an afferent nerve, the in-orbit computing function as a nerve center, the command-delivery path as an efferent nerve, and the operational agent as an effector~\cite{fang2026engineering,lei2025network}.

The \SC\ loop model draws on both Shannon's information theory and Wiener's cybernetics, while remaining distinct from the basic models of each. Shannon's theory establishes fundamental limits on information transmission, providing a theoretical basis for analyzing communication links. Wiener's cybernetics emphasizes stable and efficient control through feedback, highlighting how actions influence subsequent system states~\cite{wiener1948cybernetics}. Within the \SC\ loop, two communication links support sensing-data upload and command delivery, respectively, while a feedback-and-control mechanism closes the loop. However, unlike the conventional models, the \SC\ loop explicitly incorporates intelligent computing as a distinct stage, allowing it to represent the basic process of task execution while capturing the growing role of intelligence throughout the process. Sensing determines what is observed; communication determines what can be delivered in time; computing transforms the delivered data into decisions; and control modifies the physical process, thereby shaping future observations. Although conceptually simple, the loop involves complex couplings among its stages. These couplings imply that reliable bit delivery alone does not guarantee effective action and that feedback alone does not specify how distributed inference tasks and computing resources should be orchestrated. The \SC\ formulation therefore integrates Shannon's communication model with Wiener's feedback principle into a task-oriented systematic structure, providing a more suitable foundation for designing IoA systems for unmanned operations.

This closed-loop view also highlights an important principle for task-oriented in-orbit computing: the loop is an integrated structure, not a collection of independently-optimized components. Increasing sensing resolution may generate too much data that cannot reach a compute satellite before the control deadline. Maximizing access-link throughput may be ineffective if the onboard processor spends too much time on task-irrelevant features. Likewise, improving in-orbit computing resource may not improve the overall performance if the generated commands remain queued behind a congested inter-satellite or downlink path. Conversely, a modest volume of sensing data and a simpler model can sometimes yield better control if they provide fresh and actionable information within each cycle. The meaningful unit of IoA network design is therefore the complete in-orbit computing-supported \SC\ loop associated with a physical task, rather than a single satellite link or onboard processor.

In the loop, in-orbit computing can be hosted by a single compute satellite or distributed across multiple satellites interconnected by inter-satellite links. Multiple sensing agents contribute observations to a common decision process, which in turn coordinates multiple operational agents, while the associated processing workload can be partitioned and shared among satellites. Sensing-data upload, distributed in-orbit inference, results fusion, and control-command delivery to operational agents thus form successive stages of a unified service chain. Realizing this architecture requires adaptive communication link management under time-varying topologies and traffic demands, task-aware computation decomposition based on satellite resources and processing capabilities, and joint communication--computing design that accounts for transmission, queueing, and processing delays. These tightly coupled stages must therefore be optimized in a systematic manner, rather than treated as independent link-level or computation-level problems.

\subsection{Closed-Loop Negentropy Rate}
CNER provides a task-oriented measure for the in-orbit computing-supported \SC\ loop. Intuitively, it quantifies the actionable task-related information that successfully traverses the loop in each cycle. The emphasis is on information that can influence a physical action, not simply on bits generated by sensing agents or transported over satellite links. In the IoA, CNER thus connects satellite communication, in-orbit computing, collaborative sensing, and operational-agent control by a common objective~\cite{fang2026engineering,fang2025jsac}.

The actionable information available for control depends on three successive stages. First, a compute satellite can process only the sensing data delivered through satellite access and, when necessary, inter-satellite links. Data that cannot be delivered because of insufficient access rates, queueing, obstruction, connection interruptions, or excessive delay cannot contribute to the current decision. Second, the onboard model and processor extract only the task-relevant portion of the delivered data, depending on model quality, available computing resources, input freshness, and the inference-time budget. A more computationally expensive model is not necessarily preferable if its accuracy gain becomes available too late to affect the next action. Third, only the command information delivered through the inter-satellite and downlink paths is available to the operational agent. Loop performance is therefore jointly constrained by sensing-data delivery, onboard information extraction, and command delivery.

Under the linear-control assumptions, stabilization requires the actionable information obtained per cycle to exceed the intrinsic entropy rate of the controlled system. Intuitively, a more unstable or rapidly evolving system requires more timely information to prevent uncertainty from accumulating. The authors of \cite{fang2025jsac} established a relationship between higher CNER and an improved achievable lower bound on linear quadratic regulator (LQR) cost. This relationship gives satellite communication and in-orbit computing resource allocation a direct control interpretation: access links, inter-satellite links, and onboard processing resources should be allocated to alleviate the dominant bottleneck in completing loops with sufficient actionable information.

CNER should not be interpreted as thermodynamic negative entropy, nor as a universal replacement for latency, reliability, energy efficiency, safety, or task accuracy. Its value lies in exposing the coupling among these metrics. In practice, an IoA system can optimize CNER-oriented satellite communication and in-orbit computing resource allocation while retaining explicit constraints on command deadlines, link outages, computational energy, and control safety. This perspective also guides in-orbit computation deployment: a satellite or satellite set is preferred when it improves the completion of loops with sufficient actionable information under current connection, processing, and execution conditions, not merely because it offers greater nominal processing capacity.

\section{Collaborative In-Orbit Computing}
A single compute satellite has limited processing capability, and its accessibility and inter-satellite connection opportunities vary with orbital motion. Moreover, immediate safety responses and long-horizon mission optimization impose very different latency and computation requirements. A practical architecture should therefore treat in-orbit computing as a distributed service within a unified framework. Vertical collaboration coordinates edge, in-orbit, and cloud resources, and horizontal collaboration distributes processing across satellites. Such framework requires computation-aware data transmission and joint communication--computing design under dynamic topologies, heterogeneous resources, and intermittent connectivity. Across both forms of collaboration, the in-orbit layer provides the primary platform for latency-sensitive fusion, inference, and coordination.

\subsection{Vertical Edge--In-Orbit--Cloud Collaboration}
In-orbit computing can support an \SC\ loop only after the compute satellite receives the sensing data required for decision making. Data delivery is therefore a prerequisite rather than an ancillary step. However, some sensing agents cannot accommodate high-gain satellite communication terminals because of size, weight, and energy constraints. Directly uploading high-volume observations to a satellite may consequently be slow and energy-consuming, causing the decision deadline to be missed even when in-orbit computing resources are abundant. A further challenge is that computationally demanding tasks may exceed the capability of a single satellite or even the whole in-orbit computing layer. These challenges motivate deployable edge assistance for agent access and preprocessing, as well as selective cloud support for computation-intensive workloads.

\begin{figure}[t]
	\centering
	\includegraphics[width=0.50\textwidth]{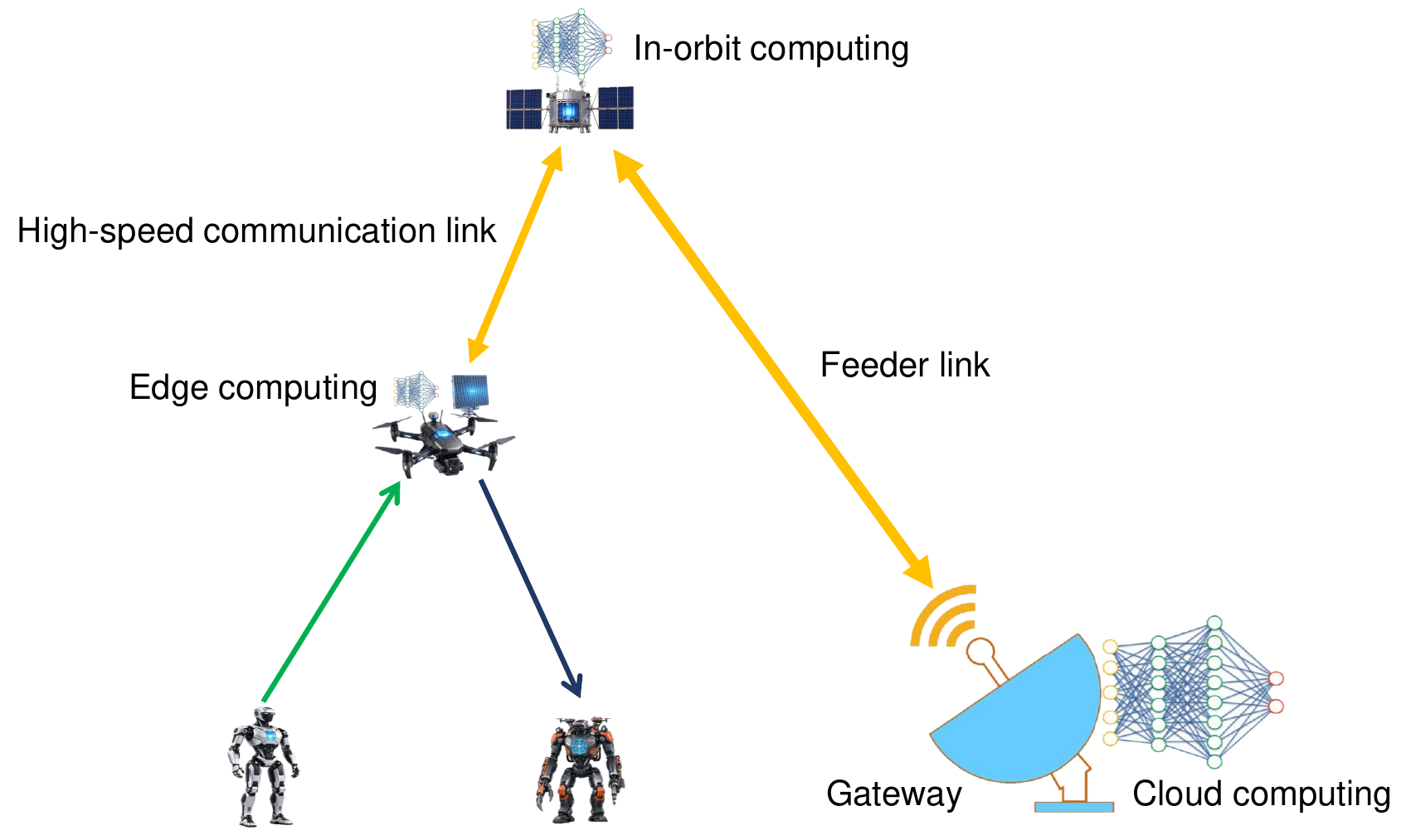}
	\caption{Vertical edge--in-orbit--cloud collaboration. An AAV-mounted EIH provides high-speed agent access and relaying, satellite-guided edge computing, and observation preprocessing, while in-orbit computing support wide-area inference and coordination. Satellite gateways connect the architecture to terrestrial cloud resources when task latency and resource conditions permit.}
	\label{fig:vertical}
\end{figure}

Fig.~\ref{fig:vertical} shows a vertical edge--in-orbit--cloud collaborative architecture. Its edge component is a deployable device with integrated communication and computing capabilities. Lei et al.~\cite{lei2025eih} referred to such a device as an \emph{edge information hub} (EIH). An AAV-mounted EIH connects nearby agents to the in-orbit computing layer and performs three complementary roles. First, it provides high-speed local access links for agents and carries high-gain satellite communication terminal, thereby serving as a high-speed relay that transfers agent observations to satellites. Second, it provides edge computing services under the guidance of satellites, which can coordinate task partitioning, inference priorities, and closed-loop deadlines. Third, it preprocesses sensing data to remove redundancy and extract task-relevant features, thereby reducing the volume of data that must ultimately be uploaded to satellites while retaining the information required for subsequent inference.

The cloud layer complements, rather than substitutes for, the edge and in-orbit layers by supporting training, global optimization, and large-scale inference as needed. Satellite gateways connect the architecture to terrestrial cloud facilities, enabling cloud offloading when task latency requirements and resource availability permit. Cloud offloading should therefore be used selectively, particularly for latency-sensitive loops.

Within this architecture, sensing data can go through three processing paths. First, data may be fully processed at the EIH, with only decisions or compact features sent to the in-orbit layer for further coordination. This path can reduce latency and backhaul demand but is constrained by the EIH's computing and energy capacity. Second, data may be preprocessed at the EIH and further analyzed in orbit or in the cloud. Filtering, region-of-interest extraction, compression, and early neural-network stages can remove redundancy while retaining information needed by an in-orbit or cloud model. Third, data may be sent to the in-orbit and/or cloud layer without local preprocessing when raw observations are needed for multi-agent fusion, or preprocessing would discard task-relevant information. 

The in-orbit computing layer must be designed jointly with the adjacent edge and cloud tiers. Agent access rates determine how quickly observations reach the EIH, while the rates of AAV--satellite and satellite--gateway links determine how quickly features or raw data reach subsequent processing locations. The distribution of computation determines queueing and inference delays at each tier. Although edge preprocessing reduces data transmission, it consumes local computational resources and may discard information needed by another agent. Compression should therefore be evaluated in terms of both its bitrate and its impact on task utility. The end-to-end latency of cloud offloading must also account for propagation, routing, gateway queueing, processing, and command-return delays. Efficient vertical collaborative computing therefore requires joint consideration of all these factors.

\subsection{Horizontal Collaboration Across Satellites}
\begin{figure}[t]
	\centering
	\includegraphics[width=0.38\textwidth]{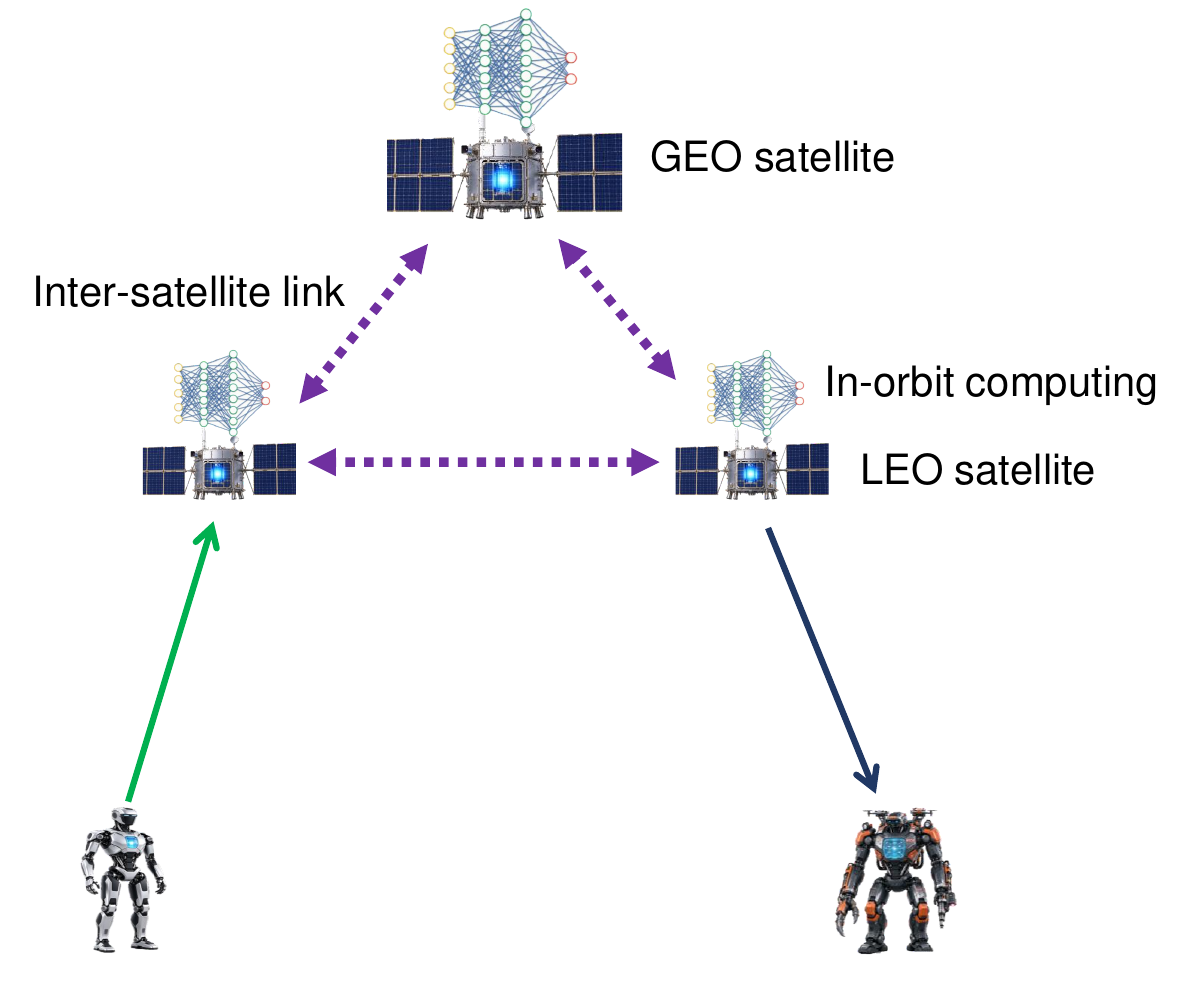}
	\caption{Horizontal multi-satellite in-orbit computing. LEO--LEO and LEO--GEO inter-satellite links carry observations from sensing agents, intermediate features, model parameters, and control outputs. In this setting, computation placement and routing must adapt to the time-varying orbital topology.}
	\label{fig:horizontal}
\end{figure}

Horizontal collaboration uses LEO--LEO and LEO--GEO inter-satellite links to distribute IoA tasks across multiple in-orbit computing nodes, as illustrated in Fig.~\ref{fig:horizontal}. One satellite may receive sensing-agent observations over access links, another may execute a neural inference stage, and a third may fuse results or forward commands toward the operational agents. Depending on the workload, satellites can use task partitioning, data parallelism, model parallelism, replication, or workload migration~\cite{denby2020orbital}.

The central challenge is that the in-orbit computing and the satellite communication are dynamically and complicatedly coupled. A model partition that minimizes processor load may create heavy intermediate-feature traffic between satellites. The shortest communication route may lead to a satellite with a full queue, low battery, or an approaching eclipse. Replicating a model on several satellites can reduce migration and routing costs but consumes extra memory. Task placement must therefore consider access-link opportunities, inter-satellite capacity, connection duration, processor heterogeneity, memory, energy, and command-return paths.

Orbital motion creates both challenges and opportunities~\cite{bhosale2024krios}. While links and visibility windows vary, much of this variation is predictable. An in-orbit computing system can reserve inter-satellite transmission resources, cache models before a service window, place checkpoints on satellites with later visibility, and migrate workloads before a connection disappears. 

Realistic energy and thermal models are indispensable for distributed in-orbit computing. Solar generation varies with orbit and eclipse, batteries have depth-of-discharge limits, and sustained accelerator workloads may trigger thermal throttling. In vacuum, convective cooling is unavailable, so heat must ultimately be rejected by radiation. Communication--computing co-design must account for the energy and time needed to transport intermediate results, the computing throughput lost to thermal throttling, and the recovery cost after faults. The value of horizontal collaboration should therefore be assessed by successfully completed \SC\ loops rather than orbital processor utilization alone.

\section{Collaborative Sensing and Collaborative Operation}
In this section, we discuss how collaborative sensing and collaborative operation can support more complex tasks. These two processes constitute the initial and final stages of the \SC\ loop, respectively, and should therefore be designed jointly with satellite communication and in-orbit computing.

\subsection{Collaborative Sensing: From Data Collection to Useful Observation}
\begin{figure}[t]
	\centering
	\includegraphics[width=0.7\columnwidth]{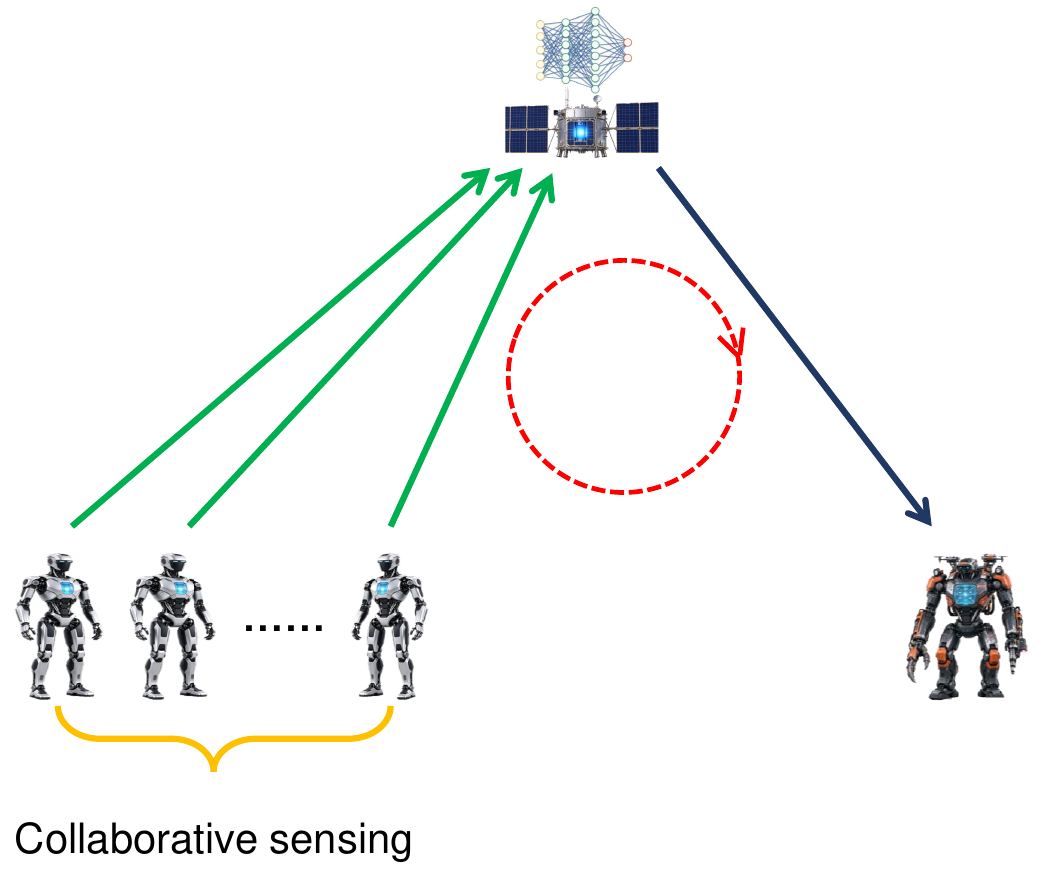}
	\caption{Collaborative sensing for in-orbit closed-loop operation. Multiple sensing agents upload complementary observations to a compute satellite, which generates a command for an operational agent. Sensing-agent activation, uplink scheduling, and in-orbit computation must satisfy a common decision deadline.}
	\label{fig:sensing}
\end{figure}

In Fig.~\ref{fig:sensing}, multiple sensing agents observe the same controlled object from different perspectives and upload data to a compute satellite, which subsequently commands an operational agent. Collaboration expands sensing coverage and provides complementary viewpoints, but indiscriminate collection can overwhelm access links and in-orbit processors. The objective is to obtain sufficient task information at the compute satellite while satisfying a decision deadline, not to maximize the total data volume uploaded.

The water-sampling model in~\cite{you2025collaborative} provides a concise characterization of sensing redundancy. A decision only requires a target amount of data, while the available sensing agents can collectively acquire more. Any excess is redundant. Under the model's assumptions, latency-minimizing collection selects sensing agents in descending order of effective communication capacity until the target is reached, rather than allocating equal resources to all agents or optimizing each access link independently. For in-orbit decision making, this principle can guide joint sensing-agent selection and access link scheduling, provided that the model's assumptions hold.

Indeed, meeting a data-volume threshold does not necessarily ensure that sufficient task-relevant information has been acquired. The utility of sensed data for complex IoA missions also depends on observation geometry, noise, calibration, correlations among sensing-agent observations, data freshness, semantic relevance, and decision deadlines. Observations from sensing agents with similar data rates may differ substantially in task utility. For example, one agent may face an occluded target, while another provides the missing perspective. The water-sampling model must therefore be extended to account for task utility rather than data quantity alone before it can serve as the basis for a general collaborative sensing policy.

This extension motivates the joint optimization of sensing-agent activation, sampling frequency, synchronization, feature extraction, compression, uplink scheduling, satellite selection, and in-orbit computation placement. In-orbit processing can fuse observations prior to downlink command delivery, identify missing viewpoints, and request additional sensing only when necessary. CNER offers a unified perspective by recognizing that a sensing strategy is valuable only if the information it acquires remains usable after satellite transmission and in-orbit processing and can inform command generation within the same cycle.

\subsection{Collaborative Operation: OCE-Aware Command Delivery}
\begin{figure}[t]
	\centering
	\includegraphics[width=0.7\columnwidth]{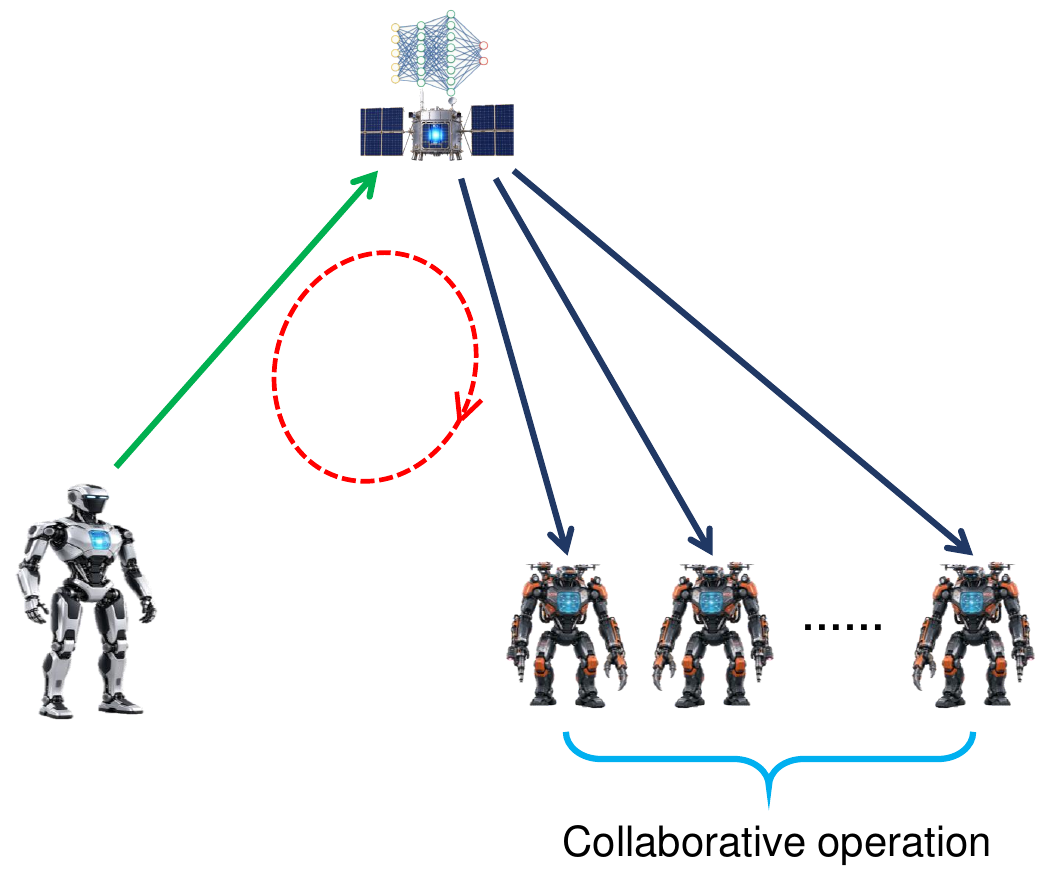}
	\caption{Collaborative operation with heterogeneous agents. A compute satellite transforms observations into commands matched to the communication and operational capabilities of different operational agents, rather than broadcasting a uniform control stream.}
	\label{fig:operation}
\end{figure}

Collaborative operation addresses tasks whose execution requirements exceed the capabilities of any individual operational embodied agent. As shown in Fig.~\ref{fig:operation}, a compute satellite coordinates multiple operational agents and combines their complementary capabilities. Because these agents may differ substantially in their capabilities for command decoding, action caching, and physical execution, a uniform high-rate command stream is unlikely to be equally effective across agents.

Operational-capability entropy (OCE) characterizes the maximum amount of control-command information that an operational agent can receive, decode, cache, and convert into physical actions within one \SC\ cycle~\cite{zhang2026oce}. It captures the agent's limitations in decoding, caching, and execution. Accordingly, the effective amount of command information is upper-bounded by the minimum of two quantities: the amount of information that the satellite downlink can deliver within the available time and the amount that the operational agent can utilize, as determined by its OCE. Transmitting command information beyond this bound may waste satellite communication and in-orbit computing resources and increase queueing delay without improving control efficacy. In-orbit computing can adapt command representations, schedule command delivery based on urgency, and avoid assigning tasks whose execution requirements exceed an agent's capabilities.

The OCE formulation in~\cite{zhang2026oce} is based on a linear control model and remains an emerging concept. It should be validated in realistic IoA systems. Nevertheless, its system-level implication is clear: collaborative sensing, in-orbit computation, and command delivery must be designed jointly. More observation processing is valuable only when it produces commands that operational agents can receive and physically execute. Likewise, additional downlink power is useful only when it alleviates a genuine command-delivery bottleneck rather than delivering extra commands that exceed the operational agent's capability.

\section{A Case Study}
This section presents a case study to illustrate how the AAV--satellite communication rate and in-orbit computing capacity jointly affect the optimal sensing-data partition. Specifically, we consider optimal sensing-data partitioning within the vertical edge--in-orbit--cloud collaboration framework described in Section III-A. The results illustrate why data transmission and processing should be designed jointly rather than being optimized in isolation.

The system comprises a sensing agent, an AAV-mounted EIH, and a compute satellite. The EIH provides high-speed local access and relaying, edge computing, and data preprocessing, while the satellite processes the offloaded data in orbit. We consider a task that can be completed through edge--satellite collaboration without cloud assistance. Following Section III-A, the sensing data are assumed to be arbitrarily divisible among three processing paths. The first portion is fully processed at the EIH. The second portion is preprocessed at the EIH to reduce its data volume and is then uploaded to the satellite for further processing. The third portion is forwarded to the satellite and fully processed in orbit. The objective is to minimize the maximum completion time among the three paths by optimizing their respective data fractions.

The simulation parameters are set as follows. The total sensing-data volume is 300k bits. The computing intensities for full processing and preprocessing are 400 and 80 cycles/bit, respectively. Preprocessing reduces the data volume to 50\% of its original size. The computing intensity for subsequent satellite processing is 40 cycles per bit of preprocessed data. The CPU frequency of the EIH is fixed at 4 GHz, and the propagation delay between the EIH and the satellite is 5 ms. We use Algorithm 1 in~\cite{lei2025eih} to determine the splitting ratios for full edge processing, joint edge--in-orbit processing, and full in-orbit processing. We evaluate in-orbit computing capacities from 6 to 9 GHz and AAV--satellite communication rates of 25 and 35 Mbps.

\begin{figure*}[t]
	\centering
	\includegraphics[width=0.80\textwidth]{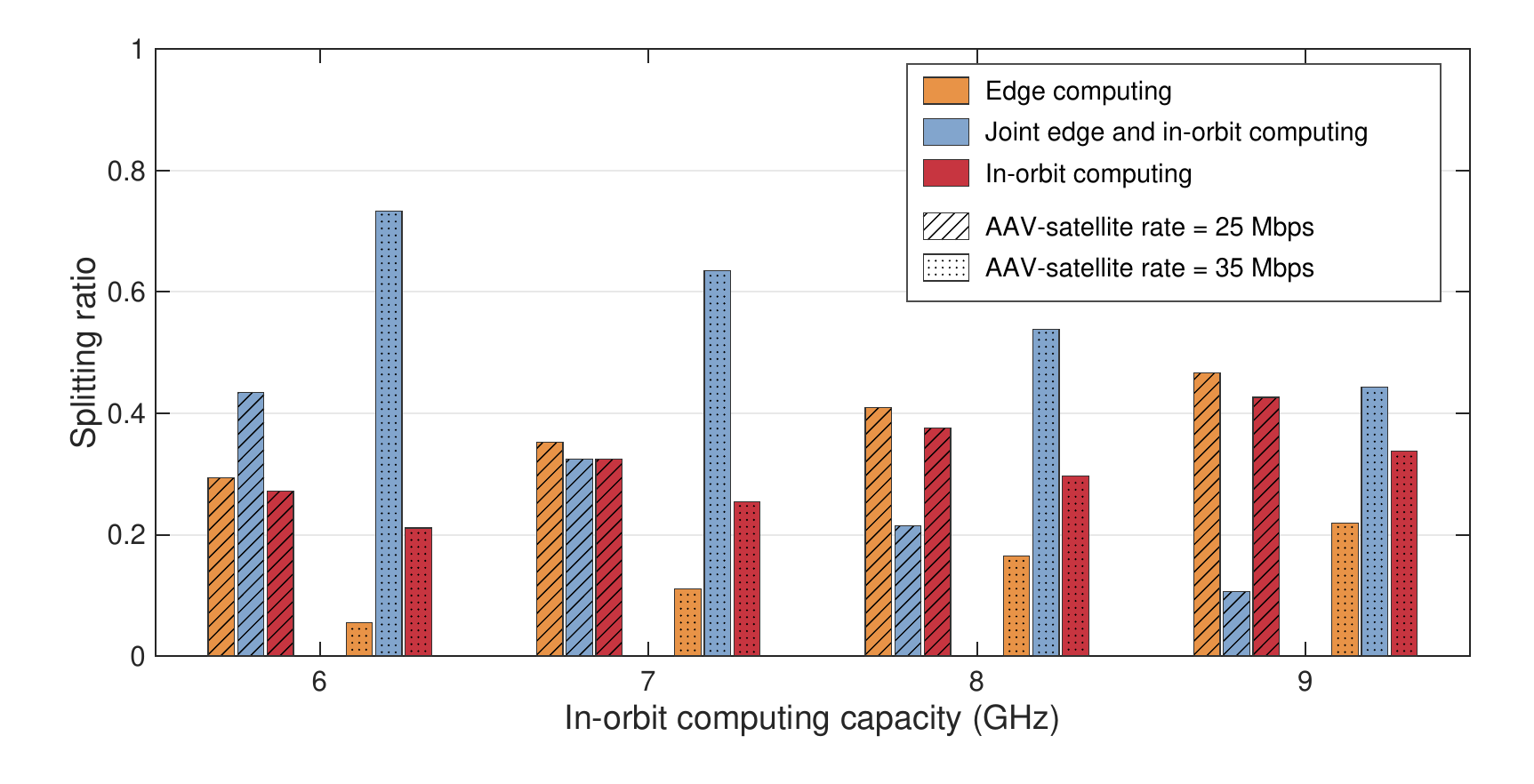}
	\caption{Optimal sensing-data splitting ratios for full edge processing, joint edge--in-orbit processing, and full in-orbit processing under different in-orbit computing capacities and AAV--satellite communication rates.}
	\label{fig:casestudy}
\end{figure*}

Fig.~\ref{fig:casestudy} presents the optimal data-splitting ratios for the three processing paths under different communication and computing conditions. For each in-orbit computing capacity, the first three bars correspond to an AAV--satellite communication rate of 25 Mbps, and the next three correspond to 35 Mbps. At a fixed communication rate, increasing the in-orbit computing capacity from 6 to 9 GHz increases the fractions assigned to full edge processing and full in-orbit processing, while reducing the joint-processing fraction. Additional satellite computing resources allow more raw data to be processed directly in orbit, thereby reducing the need for edge preprocessing. Correspondingly, the EIH can devote more of its computing resources to the portion fully processed at the edge. This trend also shows that additional in-orbit computing capacity changes how edge resources should be used to support closed-loop processing.

At a fixed in-orbit computing capacity, increasing the AAV--satellite communication rate from 25 to 35 Mbps increases the joint-processing fraction and reduces the fractions fully processed at either node. Faster transmission allows more preprocessed data to reach the satellite within a given time, while the lower computing intensity for preprocessed data reduces the satellite processing burden. The joint edge--in-orbit path therefore becomes more favorable under the minimax completion-time objective. These results show that, for the considered system, the benefit of additional in-orbit computing capacity depends on both the AAV--satellite communication rate and the EIH computing resources. Communication and computing should therefore be optimized jointly to reduce completion time and support timely \SC\ operation. Although based on a simplified divisible-data model, this case study quantitatively illustrates the end-to-end coupling highlighted by the proposed architecture.

\section{Open Research Issues}
\subsection{Closed-Loop Information Theory for In-Orbit Hierarchical Intelligence}
CNER and OCE establish useful links between information delivery and control, but current formulations rely on simplified dynamics and per-cycle abstractions. An in-orbit computing-empowered IoA is expected to combine reactive control, learned perception, foundation-model reasoning, and human supervision across local, orbital, and cloud layers. A broader theory should characterize information freshness, semantic value, model uncertainty, and action utility as data and commands traverse access links, distributed in-orbit processors, and command downlinks over multiple time scales. It should also explain when a compressed representation preserves closed-loop performance and when discarded raw data create unacceptable risk. Such a theory must complement, rather than obscure, hard latency and safety constraints.

\subsection{Joint Vertical--Horizontal In-Orbit Orchestration Under Orbital Dynamics}
Edge--in-orbit--cloud partitioning and multi-satellite collaboration are usually studied separately. Their combination creates a time-varying in-orbit orchestration problem in which agent access, inter-satellite routing, gateway connections, onboard computation queues, and command delivery interact with each other. Future orchestration should jointly deploy models on satellites, partition tasks, reserve access and inter-satellite link capacity, migrate services, and select command-return paths according to predicted orbital connections. Energy storage, eclipse, processor heterogeneity, thermal throttling, and recovery checkpoints must be included in the same decision process. 

\subsection{Trustworthy and Resilient In-Orbit Agentic Autonomy}
Embodied agents can translate digital errors into physical harm. In-orbit AI services must therefore address radiation-induced faults, stale or poisoned models, incorrect agent reasoning, spoofed observations, compromised updates, and isolation between users sharing satellite computing resources. Safety-critical reflexes should remain locally executable when in-orbit intelligence is unavailable or fails. Higher-level autonomy needs authenticated model and command delivery, runtime assurance, uncertainty estimation, rollback mechanisms, and verifiable fallback behavior. Resilience should be evaluated under satellite loss, connection disruption, corrupted inputs, and partial constellation availability, with recovery measured by IoA mission continuity rather than orbital processor uptime alone.

\section{Conclusion}
In this article, we presented an in-orbit computing-empowered IoA architecture that enables satellites to serve as \emph{in-orbit commanders} for wide-area unmanned operations. By adopting the reflex-arc-inspired \SC\ loop as the fundamental design unit, we integrated sensing, communication, computing, and control according to task requirements rather than optimizing individual components in isolation. We defined CNER as a unified task-oriented metric for system-level optimization. Within this framework, we investigated vertical edge--in-orbit--cloud and horizontal multi-satellite collaborative computing to support flexible computation deployment. We also examined collaborative sensing and OCE-aware command delivery to connect in-orbit decision making with complex task execution. The case study and accompanying discussions highlighted the importance of systematic thinking and end-to-end system design in advancing in-orbit computing-empowered IoA.

\end{document}